\documentclass{aa}  

\usepackage{textgreek}
\usepackage{amssymb}
\usepackage{graphicx}
\usepackage{txfonts}
\usepackage{lipsum}
\usepackage{subcaption}
\usepackage{lscape}
\usepackage{placeins}
\usepackage[normalem]{ulem}
\usepackage{xcolor}
\usepackage[english]{babel}

\newcommand{\felix}{HFML-FELIX, Toernooiveld 7, 6525 ED Nijmegen, The Netherlands}
\newcommand{\imm}{Institute for Molecules and Materials, Radboud University, Heyendaalseweg 135, 6525 AJ Nijmegen, The Netherlands}
\newcommand{\bologna}{Dipartimento di Chimica ``Giacomo Ciamician'', Universit\`a di Bologna, Via P.~Gobetti 85, 40129 Bologna, Italy}
\newcommand{\bolognaind}{Dipartimento di Chimica Industriale ``Toso Montanari'', Universit\`a di Bologna, Via P.~Gobetti 85, 40129 Bologna, Italy}
\newcommand{\groningen}{Kapteyn Astronomical Institute, University of Groningen, Groningen 9700 AV, Netherlands}
\newcommand{\Aditya}{Jet Propulsion Laboratory, California Institute of Technology, 4800 Oak Grove Drive, Pasadena, CA 91109, USA}

 \newcommand{\species}{$^{13}$CCH$_2$}

\begin{document}

   \title{Spectroscopic and JWST analysis of the acetylene isotopologue \species\ in protoplanetary disk spectra}
   \titlerunning{Acetylene isotopologue \species\ in protoplanetary disk spectra}

   \author{R. P. P. P. M. Rijpers\inst{1,2}\email{rick.rijpers@ru.nl}
   \and A. M. Arabhavi\inst{3,4}\email{arabhavi@astro.rug.nl}
   \and M. Melosso\inst{5}\email{mattia.melosso2@unibo.it}
   \and L. Bizzocchi\inst{5}\email{luca.bizzocchi@unibo.it}
   \and F. Tamassia\inst{6}\email{filippo.tamassia@unibo.it}
   \and S. Alessandrini\inst{5}\email{silvia.alessandrini7@unibo.it}
   \and C. Puzzarini\inst{5}\email{cristina.puzzarini@unibo.it}
   \and I. Kamp\inst{3}\email{kamp@astro.rug.nl}
   \and S. Brünken\inst{1,2} \corrauth{sandra.bruenken@ru.nl} 
   }
   \institute{\felix
   \and \imm
   \and \groningen
   \and \Aditya
   \and \bologna
   \and \bolognaind}
   
   \date{\today}
 
  \abstract
   {Mid-infrared spectra of disks around very low mass stars (VLMS) taken with the James Webb Space Telescope (JWST) are rich in hydrocarbon emission features. High column densities of species like acetylene ($\rm C_2H_2$) and its isotopologue \species\ have been identified. However, the spectroscopic database HITRAN currently reports only one ro-vibrationally resolved band in the mid-infrared region below 2000~cm$^{-1}$ for the \element[][13]{C} isotopologue.}
   {We present an updated set of ro-vibrational transitions for \species\ in the mid-infrared, including several hot-band transitions associated with the \textnu$_5$ fundamental. This updated spectroscopic dataset is used to improve the modelling of molecular emission and to test a proposed method to derive the $\rm C_2H_2$ column density in VLMS disks.}
   {Previously published experimental data for \species\ were re-analysed with a linear molecule  ro-vibrational Hamiltonian. The obtained spectroscopic constants were subsequently used to calculate the transition frequencies and Einstein $A_{\rm ul}$ coefficients of about 18\,000 ro-vibrational transitions. A synthetic slab model grid is generated for \species\ using the new dataset and the available mid-infrared data in the HITRAN spectroscopic database for $\rm C_2H_2$, spanning column densities of $10^{14}$--$10^{24.5}$~cm$^{-2}$ and temperatures of 200--600~K.}
  {We present the most complete spectral line catalogue for \species\ relevant for the 13.7~\textmu m region, including transitions from levels up to 4\textnu$_5$. Comparing the new dataset to the HITRAN \species\ entry shows that the flux levels of the brightest peak of \species, the \textnu$_5$ Q-branch, has previously been underestimated by up to a factor six.}
   {The updated spectroscopic data enable the quantitative interpretation of JWST spectra to a much higher accuracy. The simulated slab spectrum better captures several observed Q-branches of hot bands like the  2\textnu$_5$\,$\rightarrow$\,\textnu$_5$ at 13.91~\textmu m and \textnu$_4$\,+\,\textnu$_5$\,$\rightarrow$\,\textnu$_4$ at 13.98~\textmu m. With the new molecular data, we quantitatively show that the \textnu$_5$ peak Q-branch ratio of $\rm C_2H_2$ and \species\ can be used to estimate column densities accurate to within an order of magnitude.}


   \maketitle
   \nolinenumbers

\section{Introduction}
\label{Intro}

Protoplanetary disks are chemically rich and dynamic environments, where the material that remained from star formation accretes to form planets and small bodies. The knowledge of the disk structure and of its chemical composition is crucial for understanding which type of body will eventually form \citep{oeberg_astrochemistry_2021}. In this context, the study of the inner part of the disk, the birthplace of rocky planets, is particularly relevant. A mid-infrared view of inner disk regions was provided by the infrared spectrograph (IRS) onboard Spitzer in the past decade, finding several molecules including simple organics, $\rm CO_2$, and $\rm H_2O$ across a diverse set of disks \citep{carr_2008,Pontoppidan_2010,Salyk_2011}. These earlier studies also established an interesting dichotomy in the $\rm C_2H_2$ over $\rm HCN$ flux ratio between solar-type and very low mass star (VLMS) disks \citep{pascucci_2009,pascucci_2013}.

The higher sensitivity and spectral resolving power of the mid-infrared instrument's medium resolution spectrometer (MIRI/MRS) onboard the James Webb Space Telescope \citep[JWST,][]{wells_2015, argyriou_2023} has allowed first detections of less abundant species such as rare isotopologues, e.g. $\rm ^{13}CO_2$ \citep{grant_2023,2025ApJ...984L..62A}, singly \element[][13]{C}-substituted acetylene, and other hydrocarbons ranging from one to six carbon atom species  \citep{tabone_rich_2023,arabhavi_abundant_2024,kanwar_minds_2024,morales-calderon_minds_2025,arabhavi_brown_dwarf_2025}. JWST guaranteed time observations and general observer programs including Mid-INfrared Disk Survey \citep[MINDS,][]{henning_minds_2024}, JWST Disk Infrared Spectral Chemistry Survey \citep[JDISCS,][]{2024ApJ...963..158P}, and several others have observed few hundreds of disks. Analysis and interpretation of such a wealth of data critically depend on the availability of comprehensive spectroscopic information for the molecular tracers, not limited to their main species, but also extended to rarer isotopologues.

In particular, $\rm C_2H_2$ emission has been found to originate from extremely high column densities (approximately $10^{20}$--$10^{22}$~cm$^{-2}$) and high temperatures (approximately 500~K), leading to optically thick spectra \citep{dishoeck_disks_2023, kamp_minds_2023, tabone_rich_2023, arabhavi_abundant_2024, kanwar_minds_2024}.
Because of the lower abundance of \element[][13]{C} relative to \element[][12]{C}, \species\ is expected to produce optically thin emissions, allowing for the retrieval of more reliable estimates of the relevant column densities and excitation temperatures. Moreover, accurate modelling of singly \element[][13]{C}-substituted acetylene is vital to the analysis of species such as $\rm C_2H_2$, $\rm HCN$, and $\rm H_2O$ due to their large spectral overlap, thus enabling better constraints of the chemical composition of planet-forming disks. The $\rm C_2H_2$-to-\species\ abundance ratio can be better constrained as well, offering an estimate of carbon fractionation and a probe for the chemistry in planet-forming regions.

Ideally, one should be able to perform a spectral modelling of the main and singly \element[][13]{C}-substituted acetylene isotopologues with the same accuracy. However, this requires a comprehensive set of ro-vibrational data for the rare isotopologue in the spectral range of interest, not limited to the fundamental transitions but also including all the contributing hot bands. The HITRAN database \citep{hitran2024} provides extensive mid-infrared ro-vibrational data for $\rm C_2H_2$, but for \species\ the information is limited to ro-vibrational transitions belonging to the \textnu$_5$ fundamental bending vibration. Other databases, like GEISA \citep{delahaye_geisa_2021} or ExoMol \citep{tennyson_exomol_2016}, do not report Einstein coefficients for spontaneous emission ($A_{\rm ul}$) or do not contain any acetylene isotopologue data, respectively.

Here we present an improved dataset for \species\ derived from the fitting of literature data to an effective Hamiltonian and from quantum chemical intensity calculations. We demonstrate the astrophysical use of this new dataset by applying the simple $\rm C_2H_2$ gas column density estimator to it, proposed by \cite{arabhavi_brown_dwarf_2025}, where a flux ratio is taken of the $\rm C_2H_2$ Q-branch and the \species\ Q-branch.
Our application highlights the importance of more complete molecular data of isotopologue species for recovering accurate molecular abundances from medium-resolution infrared observations.

\section{Methods}

Acetylene is a neutral, closed-shell linear hydrocarbon of $\rm D_{\infty h}$ symmetry. The introduction of a carbon isotope reduces the symmetry to $\rm C_{\infty v}$. This lowering of symmetry removes the $g/u$ labels, and infrared transitions that are symmetry-forbidden in the main $\rm ^{12}C_2H_2$ isotopologue, such as the \textnu$_4$ fundamental bending vibration, become allowed in the singly substituted $^{13}$C isotopologue. The emission spectrum of the \element[][13]{C} isotopologue is therefore much more complex than that of the main isotopologue.

The spectroscopic quantities required to model molecular emission in the mid-infrared spectra of protoplanetary disks include transition frequencies ($\nu_{\rm ul}$), upper- and lower-state energies ($E_{\rm u}$ and $E_{\rm l}$), state degeneracies ($g_{\rm u}$ and $g_{\rm l}$), partition functions as function of temperature ($Q(T)$), and Einstein coefficients for spontaneous emission ($A_{\rm ul}$). These quantities provide the fundamental input for radiative-transfer calculations performed with tools such as the prodimopy code \citep{woitke_prodimo_2016}.

The singly substituted \element[][13]{C} isotopologue of acetylene has been extensively investigated from a spectroscopic point of view. A large set of high-resolution ro-vibrational transitions have been detected, assigned, and analysed in a global fit, providing an extensive set of molecular spectroscopic parameters \citep{dilo2002infrared, fusina_anharmonic_2002}. Despite this large amount of spectroscopic data, spectral predictions suitable for astronomical applications, namely including intensity information, are not readily available. In particular, the HITRAN database for \species\ currently includes only spectroscopic data associated with the \textnu$_5$ fundamental band in the MIRI/MRS spectral range.
To fill this gap, we performed an extended reanalysis of this band system which also includes the most intense hot-bands associated with the \textnu$_5$ fundamental.

   \begin{figure}[ht!]
   \centering
   \includegraphics[width=0.95\linewidth]{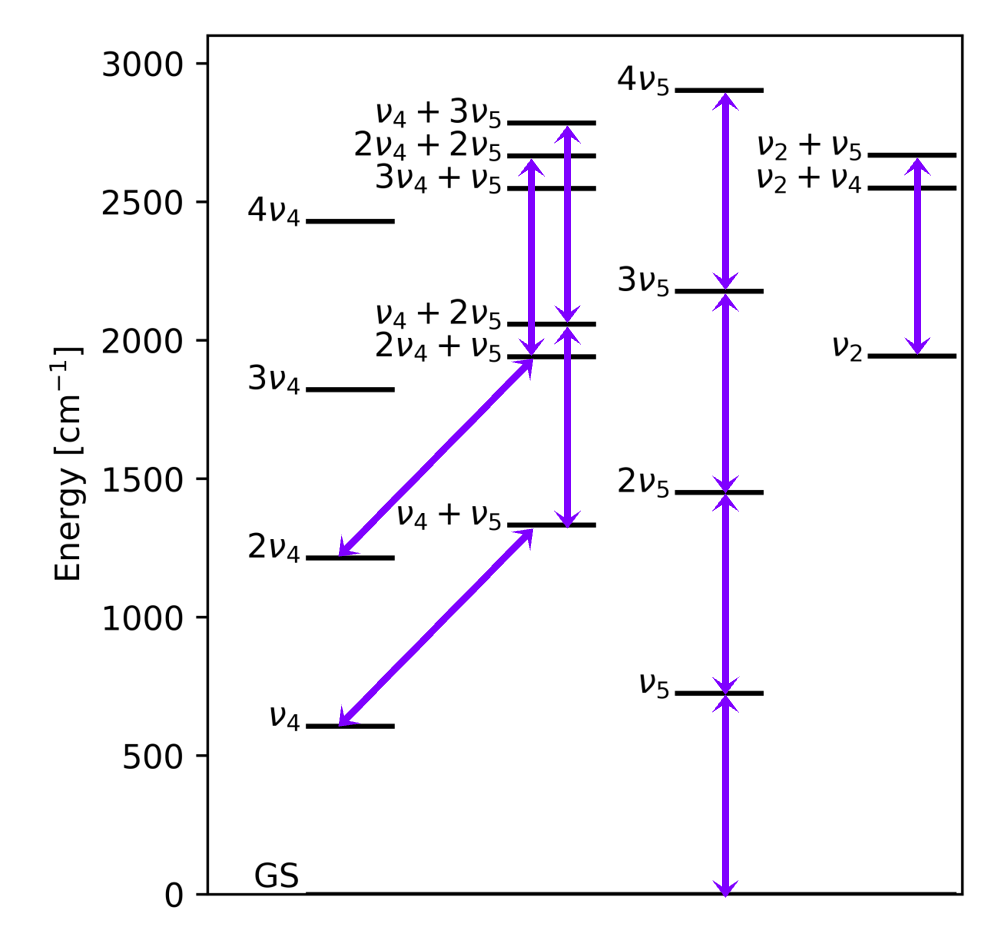}
      \caption{The vibrational energy level diagram of \species\ up to 3000~cm$^{-1}$. The vibrational bands included in the spectral line catalogue are shown with arrows and listed in Table \ref{table:states}.}
         \label{fig:polyads}
   \end{figure}

\subsection{Effective Hamiltonian fit and intensity modelling}

The reanalysis was performed using the CALPGM suite of programs \citep{pickett_fitting_1991}. The SPFIT code was first used to determine the best set of effective spectroscopic parameters, whereas SPCAT was employed to compute the corresponding spectral predictions and line strength information. In order to obtain the most accurate modelling of the band profile observed in VLMS disk spectra, a number of hot bands must be included in the model. This implies that several high-energy vibrational levels, involved in hot bands transitions, should be taken into account in the calculation. 
All \species\ vibrational levels up to $G_{\rm c} = 3000$~cm$^{-1}$ are shown in Fig.\,\ref{fig:polyads}.

The experimental data available for \species\ originate from vibrational spectra recorded by \cite{dilo2002infrared} and \cite{fusina_anharmonic_2002} using a BOMEM DA3.002 Fourier transform interferometer with a resolution of 0.004 to 0.008~cm$^{-1}$. The full dataset, whose accuracy is between $4\times10^{-4}$ and $8\times10^{-4}$~cm$^{-1}$, has been reported in the Supplementary Information of \cite{robert_vibrationrotation_2009}.
From the complete dataset of \cite{robert_vibrationrotation_2009}, only transitions involving vibrational states relevant to the \textnu$_5$ hot band system were re-analysed. The selected data were not restricted to bands observed in the \textnu$_5$ spectral region, but included any experimentally observed band providing spectroscopic constraints on the states required for the model. This approach yields a complete description of all \textnu$_5$ hot bands originating from vibrational levels below 2200~cm$^{-1}$, with the sole exception of the 3\textnu$_4$ state, for which no experimental data were available.
The energy landscape up to 2200~cm$^{-1}$ encompasses the \textnu$_2$, \textnu$_4$ and \textnu$_5$ singly-excited states, as well as several overtone (2\textnu$_4$, 3\textnu$_4$, 2\textnu$_5$, 3\textnu$_5$) and combination states (\textnu$_4$+\textnu$_5$, 2\textnu$_4$+\textnu$_5$, \textnu$_4$+2\textnu$_5$).

The analysis of the experimental data have been performed employing a linear molecule effective Hamiltonian composed by ro-vibrational and $l$-type terms, following the same procedure used for cyanoacetylene and its isotopologues in recent years \citep{bizzocchi_hc3n_2017,Bizzocchi2026,melosso2020extensive,Jiang2021,tamassia_hc3n_2022,PANIZZI2026110014}. The full details of the Hamiltonian are given by \cite{bizzocchi_hc3n_2017}.
As far as the intensity predictions are concerned, SPCAT combines the effective Hamiltonian parameters with vibrational dipole moment derivatives $\Theta_{ab}$ and ro-vibrational partition function values. The latter were taken from the HITRAN total internal partition Sums (TIPS, \citealt{2025JQSRT.34509568G}), while the dipole moment derivative for the \textnu$_5$ fundamental has been calculated to be $\Theta_{5}=0.19785$~D at the ae-CCSD(T)/cc-pCVQZ level of theory using CFOUR \citep{matthews_cfour_2020}. For the details about the intensity calculations, readers are referred to \cite{tamassia_hc3n_2022}.
Finally, the Einstein coefficient $A_{\rm ul}$ in SI units has been calculated for each transition using
\begin{equation} \label{eq:Aul}
    A_{\rm ul} = \frac{16 \pi^{3} \nu_{\rm ul}^{3} S_{\rm ul}^2}{3\epsilon_0hc^{3} g_{\rm u}}
\end{equation}
where $\epsilon_0$ is the vacuum permittivity, $h$ the Planck constant, $c$ the speed of light, $g_{\rm u}$ the degeneracy of the upper energy level, $\nu_{\rm ul}$ the transition frequency, and $S_{\rm ul}$ the ro-vibrational dipole derivative.
The resulting spectral predictions were converted into a HITRAN 160-par filetype, for use with prodimopy\footnote{\url{https://gitlab.astro.rug.nl/prodimo/prodimopy}}.

\subsection{Astronomical slab modelling}

To demonstrate the importance of the new \species\ data for interpreting mid-infrared emission from protoplanetary disks, we employ simple 0D slab models using prodimopy \citep{arabhavi_abundant_2024}. We model the \species\ emission in local thermal equilibrium (LTE) over a range of column densities ($N$ in cm$^{-2}$), temperatures ($T$ in kelvin), and emitting areas ($\pi R^2$, where $R$ is the equivalent emitting radius). The model solves the radiative transfer equation utilizing the spectroscopic data presented in this work alongside the HITRAN partition sums \citep{2025JQSRT.34509568G}. More details about the slab model implementation can be found in \citet{arabhavi_abundant_2024}.

\section{Results}

\subsection{Effective Hamiltonian fit and intensity simulation}

The data used in this work, taken from the supplementary information of \cite{robert_vibrationrotation_2009} and originally measured by \cite{dilo2002infrared} and \cite{fusina_anharmonic_2002}, include 4673 ro-vibrational lines, belonging to 23 bands and connecting 14 vibrational states (see Table\,\ref{table:robert}).
With respect to the original dataset, seven lines were excluded from the fit because of their large residuals (observed$-$calculated), while for 78 lines the measurement uncertainty has been slightly increased either to avoid fit instability or because the original uncertainty appeared to be too optimistic.
The maximum $J_{\rm u}$ value recorded experimentally and included for each band spans between 20 and 52, with an average value of 32 (exact values are listed in Table\,\ref{table:robert}).  

\begin{table}[htb!]
	\caption{Vibrational bands of  \species\ re-analysed in this work.}
	\label{table:robert}
	\centering
    \small
	\begin{tabular}{rrrccl}
		\hline\hline \\[-1.5ex]
		\multicolumn{2}{c}{Band} & Lines & $J_\mathrm{u,max}$ & Residuals & Ref. \\[0.5ex]
		upper level & lower level &  & & ($\times 10^{-4}$~cm$^{-1}$) & \\[0.5ex]
		\hline \\[-1.5ex]
		\textnu$_4$                   &  GS                            &   86   &  31  &  3.3 & 1 \\[0.5ex]
		\textnu$_5$                   &  GS                            &  136   &  52  &  1.8 & 1 \\[0.5ex]
		2\textnu$_4$                  &  GS                            &   73   &  24  &  3.1 & 1 \\[0.5ex]
		2\textnu$_5$                  &  GS                            &   44   &  26  &  2.4 & 1 \\[0.5ex]
		2\textnu$_4$                  &  \textnu$_4$                   &  112   &  26  &  5.3 & 1 \\[0.5ex]
		2\textnu$_5$                  &  \textnu$_5$                   &  324   &  48  &  2.3 & 1 \\[0.5ex]
		2\textnu$_4$                  &  \textnu$_5$                   &  117   &  26  &  3.7 & 1 \\[0.5ex]
		\textnu$_4$ +  \textnu$_5$    &  GS                            &  156   &  48  &  1.9 & 1 \\[0.5ex]
		\textnu$_4$ +  \textnu$_5$    &  \textnu$_4$                   &  436   &  46  &  2.4 & 1 \\[0.5ex]
		\textnu$_2$                   &  GS                            &   24   &  20  &  3.7 & 2 \\[0.5ex]
		\textnu$_2$                   &  \textnu$_5$                   &   86   &  31  &  1.8 & 2 \\[0.5ex]
		3\textnu$_5$                  &  GS                            &   88   &  31  &  2.7 & 1 \\[0.5ex]
		3\textnu$_5$                  & 2\textnu$_5$                   &  337   &  41  &  3.0 & 1 \\[0.5ex]
		\textnu$_4$ + 2\textnu$_5$    &  \textnu$_5$                   &  282   &  39  &  2.5 & 1 \\[0.5ex]
		\textnu$_4$ + 2\textnu$_5$    &  \textnu$_4$ +  \textnu$_5$    &  657   &  39  &  3.0 & 1 \\[0.5ex]
		2\textnu$_4$ +  \textnu$_5$   &  GS                            &  165   &  33  &  2.1 & 1 \\[0.5ex]
		2\textnu$_4$ +  \textnu$_5$   &  \textnu$_4$                   &  254   &  40  &  2.1 & 1 \\[0.5ex]
		2\textnu$_4$ +  \textnu$_5$   & 2\textnu$_4$                   &  527   &  38  &  3.7 & 1 \\[0.5ex]
		\textnu$_2$ +  \textnu$_5$    &  GS                            &   95   &  37  &  2.2 & 2 \\[0.5ex]
		\textnu$_2$ +  \textnu$_5$    &  \textnu$_4$                   &   81   &  26  &  4.2 & 2 \\[0.5ex]
		4\textnu$_5$                  &  \textnu$_5$                   &  171   &  26  &  4.0 & 1 \\[0.5ex]
		2\textnu$_4$ + 2\textnu$_5$   &  \textnu$_5$                   &  154   &  29  &  5.0 & 1 \\[0.5ex]
		\textnu$_4$ + 3\textnu$_5$    &  \textnu$_4$                   &  268   &  25  &  4.8 & 1 \\[0.5ex]
		\hline \\[-1ex]
	\end{tabular}
    \tablebib{
      (1)~\citet{dilo2002infrared}; (2) \citet{fusina_anharmonic_2002}.
    }
\end{table}

A set of 157 spectroscopic parameters was used in the effective Hamiltonian analysis, 37 of which were constrained to be equal to other parameters or extrapolated from those which were actually fitted. 
The final weighted root-mean-square error of the global fit is 1.11, indicating that the dataset is reproduced within the estimated uncertainties of $(1-6)\times 10^{-4}$\,cm$^{-1}$. The band averaged residuals for each vibrational band are listed in Table 1. They are calculated as the root-mean-square of the individual differences between the experimental transition energies and those calculated with the best spectroscopic parameters.

\begin{table}[htb!]
	\caption{Vibrational bands of \species\ included in the spectral simulations.}
	\label{table:states}
	\centering
	\begin{tabular}{rrrr}
		\hline\hline \\[-1.5ex]
		upper level & lower level & $\Delta G_{\rm c}~(\rm cm^{-1})$\tablefootmark{a} & $\Delta G_{\rm c}$~(\textmu m) \tablefootmark{a} \\[0.5ex]
		\hline \\[-1.5ex]
		\textnu$_5$                 & GS                         &  725.8 & 13.78 \\[0.5ex]
		\textnu$_4$ + \textnu$_5$   & \textnu$_4$                &  723.6 & 13.82 \\[0.5ex]
		2\textnu$_5$                & \textnu$_5$                &  721.4 & 13.86 \\[0.5ex]
		3\textnu$_5$                & 2\textnu$_5$               &  716.9 & 13.95 \\[0.5ex]
		\textnu$_4$ + 2\textnu$_5$  & \textnu$_4$ + \textnu$_5$  &  718.8 & 13.91 \\[0.5ex]
		2\textnu$_4$ + \textnu$_5$  & 2\textnu$_4$               &  721.2 & 13.87 \\[0.5ex]
		\textnu$_2$ + \textnu$_5$   & \textnu$_2$                &  724.2 & 13.81 \\[0.5ex]
		4\textnu$_5$                & 3\textnu$_5$               &  712.5 & 14.04 \\[0.5ex]
		2\textnu$_4$ + 2\textnu$_5$ & 2\textnu$_4$ + \textnu$_5$ &  718.7 & 13.92 \\[0.5ex]
		\textnu$_4$ + 3\textnu$_5$  & \textnu$_4$ + 2\textnu$_5$ &  715.8 & 13.97 \\[0.5ex]
		\hline \\[-1ex]
	\end{tabular}
    \tablefoot{Rotational levels up to $J_{\rm u}=70$ were included for each band.\\
    \tablefoottext{a}{$\Delta G_{\rm c}=G($\textnu$_{\rm u})-G($\textnu$_{\rm{l}})$ refers to the vibrational band origins.}}
\end{table}

Ab initio integrated band intensities have been calculated at the ae-CCSD(T)/cc-pCVQZ level of theory with CFOUR \citep{matthews_cfour_2020}.
Anharmonicity effects were incorporated by applying second-order vibrational perturbation theory (VPT2) to the ae-CCSD(T)/cc-pCVQZ anharmonic force field. The resulting uncertainty in the intensity is better than 10\% \citep{Carnimeo_intensity_2013}. The computed integrated band intensities have then been compared with experimental data. The calculated value for the $\rm ^{12}C_2H_2$ \textnu$_5$ transition is $S_{\rm p} ($\textnu$_5,296~\rm K) = 620.4~cm^{-2}~atm^{-1}$, which compares well with the experimental value of $636\rm ~cm^{-2}~atm^{-1}$ reported by \cite{mandin_line_2000}. For \species, the calculated intensity is $S_{\rm p} ($\textnu$_5,296~\rm K) = 524.8 \rm ~cm^{-2}~atm^{-1}$, which agrees within the uncertainty with the value of $559\rm ~cm^{-2}~atm^{-1}$ reported by \cite{weber_thesis_1992} for the \textnu$_5$ band of this isotopic species.

The calculated integrated band intensity was converted to the vibrational dipole moment derivative and used in the effective Hamiltonian simulation in SPCAT.
The simulation was run at a temperature of 296~K, using a partition function value of 1655.71 taken from HITRAN \citep{hitran2024}, for all vibrational bands given in Table\,\ref{table:states} with rotational quantum number $J$ up to 70 in each band. The output of SPCAT is transformed into a datafile format used by HITRAN, and the Einstein $A_{\rm ul}$ coefficients are calculated for each ro-vibrational line using Eq.\,\eqref{eq:Aul}. The complete simulated line list as described in Table \ref{table:states}, including calculated transition frequency and intensity uncertainties, is available open access on Zenodo. No broadening parameters were computed in this work, and therefore the corresponding fields are set to zero in the line list. We propose to add this line list to the HITRAN database.

\subsection{Simulated emission spectra}

\begin{figure}[ht!]
   \centering
   \includegraphics[width=0.95\linewidth]{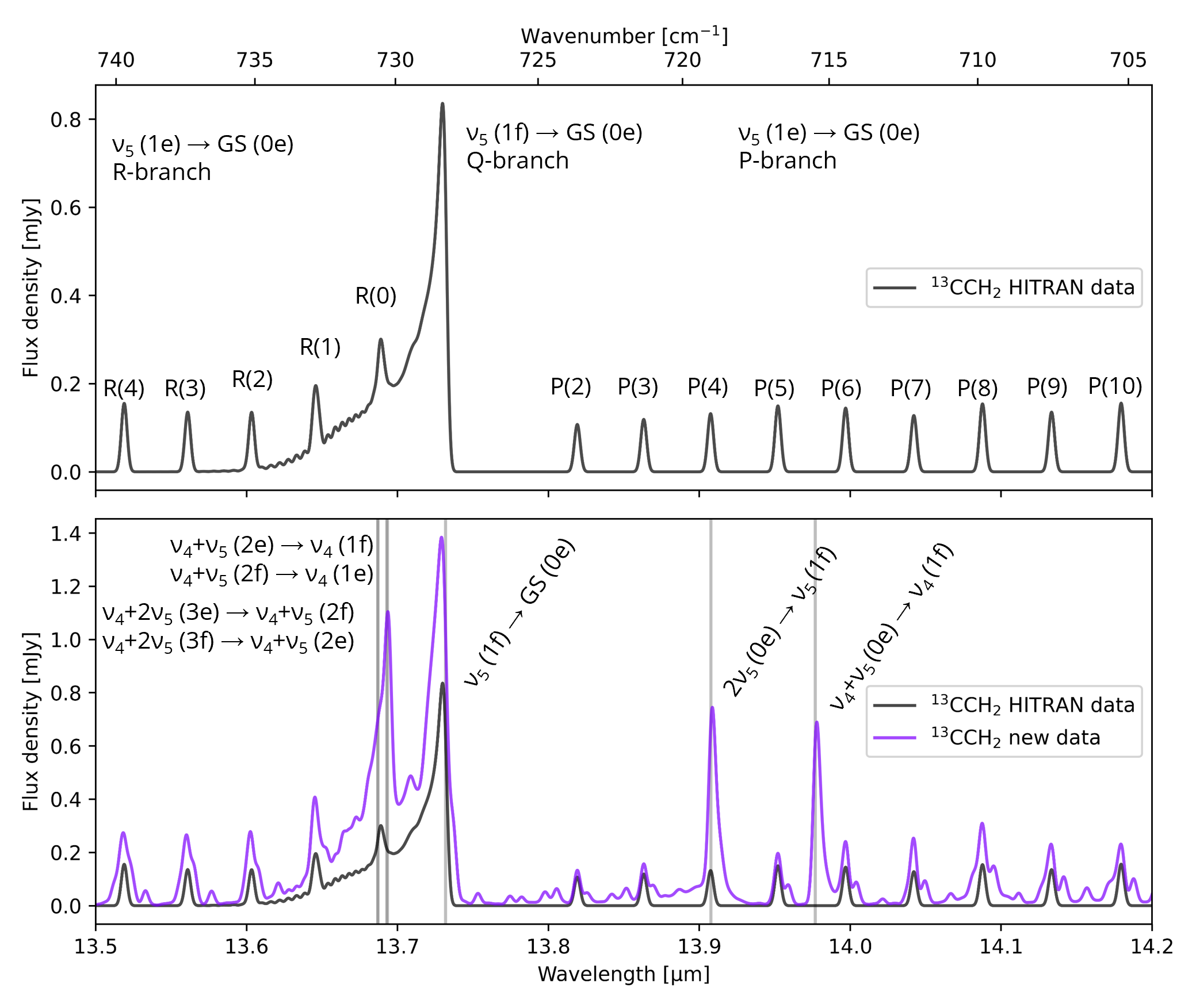}
      \caption{An exemplary synthetic slab model of \species\ generated using the current HITRAN data in black and the new dataset in purple. Labels and grey vertical lines indicate the most intense ro-vibrational transitions and Q-branches in each spectrum. Please note that both parity branches are indicated in some cases but that they can not be resolved in the spectrum.}
         \label{fig:spectrum_labelled}
   \end{figure}

\begin{figure*}[ht!]
   \centering
   \includegraphics[width=\hsize]{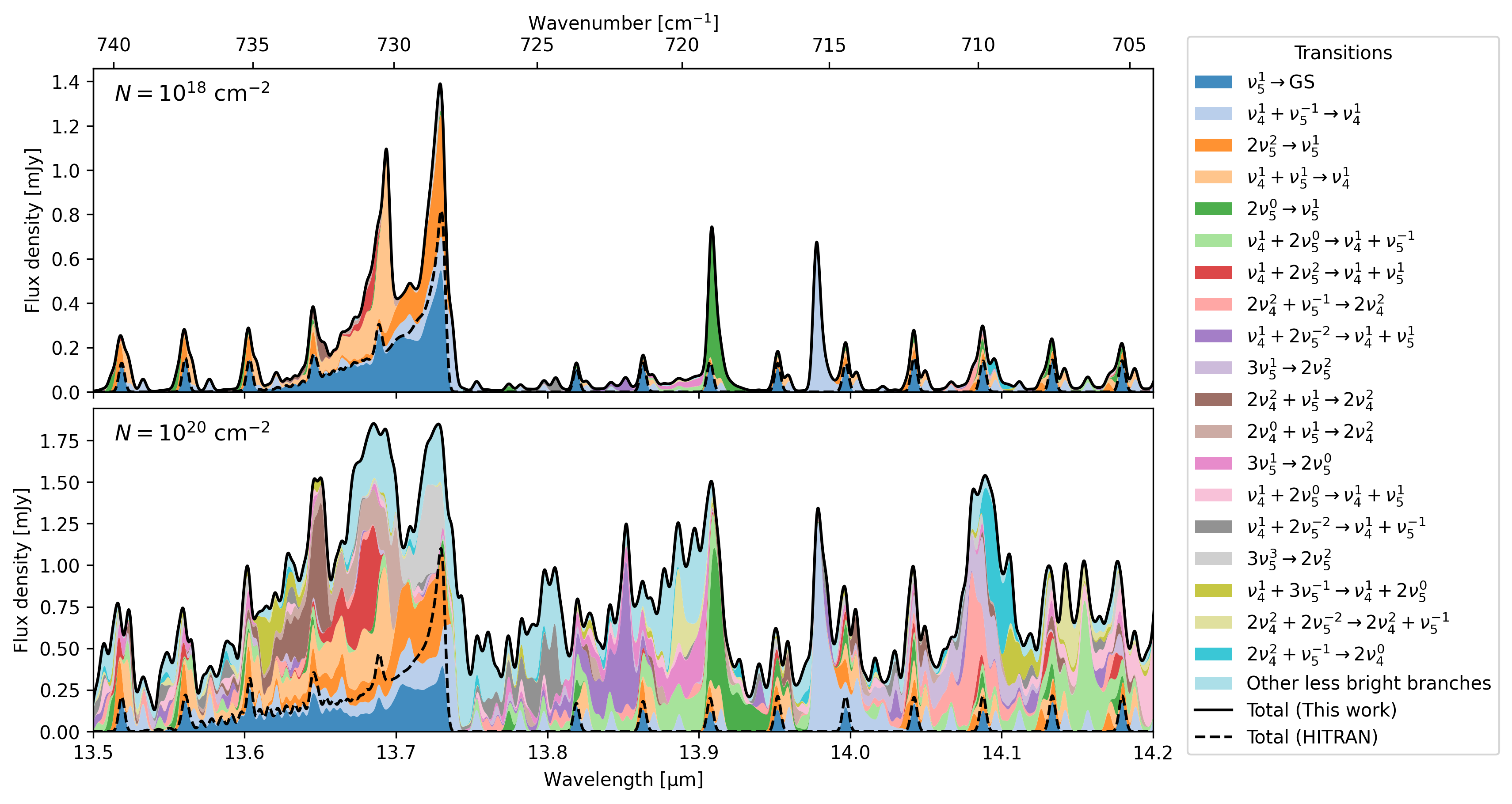}
      \caption{Synthetic slab model spectra of \species\ at  $T=325\rm ~K$, $R=0.03\rm ~au$, distance of 150~pc using the updated spectroscopic data presented in this work (solid lines) and the HITRAN data (dashed lines). The column densities of top and bottom panels are $N=10^{18}\rm ~cm^{-2}$ and $10^{20}\rm ~cm^{-2}$ respectively. The filled regions show the contribution of different vibrational branches to the total flux. The superscripts on the bending modes ($\nu_4^{l_4}$ and $\nu_5^{l_5}$) denote their respective vibrational angular momentum quantum numbers.}
         \label{fig:2spectra}
   \end{figure*}

Figure\,\ref{fig:spectrum_labelled} shows synthetic spectra of \species\ generated using prodimopy at $T=325\rm ~K$, $N=10^{18}\rm ~cm^{-2}$, and $R=0.03\rm ~au$. The spectra are calculated at a high spectral resolving power of $10^5$ and then further convolved to a lower spectral resolving power of 3000 representative of the MIRI/MRS instrument. The figure shows that the newly added transitions contribute in two major ways. First of all, several Q-branches of hot bands are visible close to the fundamental \textnu$_5$\,$\rightarrow$\,$\mathrm{GS}$ transition (the only transition available in HITRAN) in the $13.7$~\textmu m region. But the overall intensity also has increased due to a large number of P, Q and R branches from the numerous transitions that are now modelled. This is highlighted in more detail in Fig.\,\ref{fig:2spectra}. The figure compares the synthetic spectrum calculated using the HITRAN database (dashed line) against the one generated using the expanded spectroscopic data presented in this work (solid black line) for two different column densities. The colour-filled regions detail the fractional contribution of various individual vibrational transitions (listed in Table\,\ref{table:states}) to the total flux at column densities of $10^{18}~\mathrm{cm}^{-2}$ (top panel) and $10^{20}~\mathrm{cm}^{-2}$ (bottom panel).  
This comparison clearly illustrates the critical importance of including higher-energy ro-vibrational transitions in addition to the fundamental transition (\textnu$_5$\,$\rightarrow$\,$\mathrm{GS}$). The top panel demonstrates that even at moderate column densities ($N=10^{18}~ \mathrm{cm}^{-2}$), while the Q-branch of the fundamental \textnu$_5$\,$\rightarrow$\,$\mathrm{GS}$ transition dominates the main peak near $13.73$~\textmu m, hot bands such as 2\textnu$_5$\,$\rightarrow$\,\textnu$_5$ and \textnu$_4$\,+\,\textnu$_5$\,$\rightarrow$\,\textnu$_4$ already contribute substantially. These transitions also produce additional prominent emission features -- such as those near $13.9$~\textmu m and $14.0$~\textmu m, most clearly seen in Figure \ref{fig:2spectra} -- that are absent in the HITRAN-based model. This effect is drastically amplified at higher column densities, as shown in the lower panel ($N=10^{20}~\mathrm{cm}^{-2}$). In this optically thick regime, the fundamental band saturates, and the mid-infrared emission becomes dominated by a complex blend of numerous hot bands. Consequently, the total modelled flux is underpredicted when calculated using the limited line list available in HITRAN. 
The discrepancy in flux levels for the \textnu$_5$\,$\rightarrow$\,$\mathrm{GS}$ transition, calculated with the HITRAN data versus the new data, arises because the new data incorporate higher-energy transitions that contribute to self-absorption, which becomes larger at larger column densities. The column densities and temperatures of \species\ in disks around VLMS have been reported to be as high as $6\times10^{20}\rm ~cm^{-2}$ and 525~K, respectively \citep[assuming a $\rm C_2H_2$-to-\species\ abundance ratio of 35:1,][]{tabone_rich_2023,arabhavi_abundant_2024,kanwar_minds_2024,morales-calderon_minds_2025}.

\begin{figure}[ht!]
\centering
\includegraphics[width=0.95\linewidth]{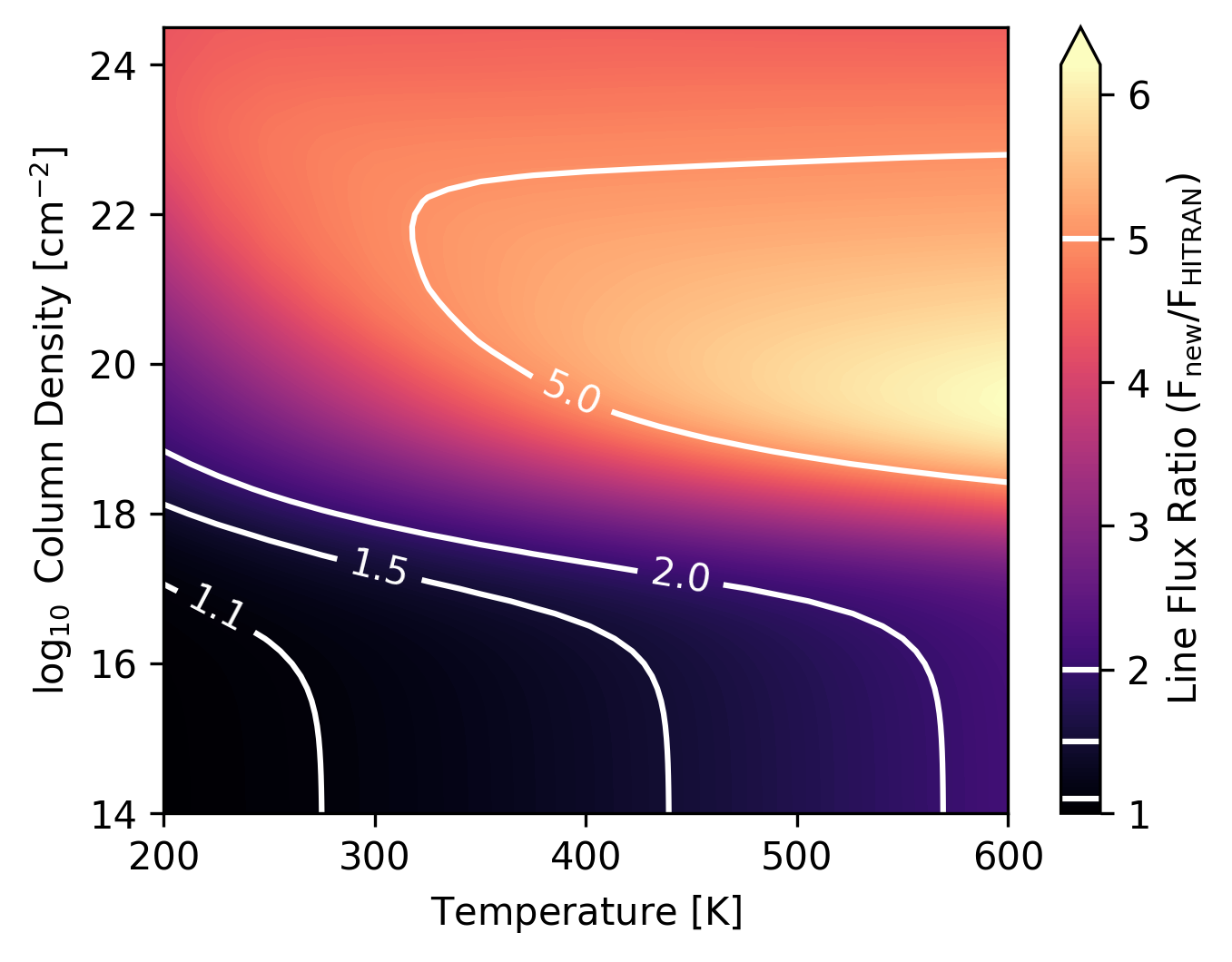}
  \caption{Ratio of the integrated flux between 13.6 and 13.75~\textmu m between new (this work) and HITRAN data for \species.}
     \label{fig:errorratio}
\end{figure}

The high sensitivity of the MIRI/MRS instrument provides high signal-to-noise spectra (>100 in faint VLMS disks) which require high quality synthetic spectra for retrievals. Figure~\ref{fig:errorratio} shows the ratios of integrated line fluxes calculated using the new data and the \species\ \textnu$_5$\,$\rightarrow$\,GS HITRAN data. This figure demonstrates that the use of the HITRAN data results in line fluxes up to six times smaller than those obtained with the newer data. The difference in flux is more than 50\% in the column density and temperature regime typically reported in VLMS disks \citep{tabone_rich_2023,arabhavi_abundant_2024,kanwar_minds_2024,morales-calderon_minds_2025}. Since the combined $\rm C_2H_2$\,+\,\species\ species form a pseudo-continuum emission in the observed spectra, it becomes more important to accurately model the fainter or less abundant species, such as \species\ \citep{tabone_rich_2023, arabhavi_abundant_2024, kanwar_minds_2024, morales-calderon_minds_2025, patapis_jwstmiri_2025}. The new \species\ line data constrain the physical conditions better and break degeneracies between temperature and column density retrieved when the emission from the main isotopologue is optically thick. Additionally, the vibrational band centre of the $\rm HCN$ \textnu$_2$ fundamental mode is approximately $711~ \rm cm^{-1}$ (14.06~\textmu m). Any transition between two vibrational levels with one quantum difference of \textnu$_2$ in $\rm HCN$ will appear in the region of 13.9--14.05~\textmu m. These overlap with several intense (e.g. the P(6) transition of the \textnu$_5$ fundamental, the \textnu$_4$\,+\,\textnu$_5$\,(0e)\,$\rightarrow$\,\textnu$_4$\,(1f) Q-branch, see Figure \ref{fig:spectrum_labelled}) and less intense transitions of \species. Hence, accurate measurements of $\rm HCN$ column densities, temperatures, and emitting area require proper modelling of \species\ for VLMS disks.

\subsection{Isotopologue flux ratio as a measure of column density}

Accurately modelling the observed VLMS disk spectra can be challenging due to numerous molecular species present in the spectra \citep[e.g.][]{arabhavi_abundant_2024}, and the high column densities requiring multiple slab components for individual species \citep[e.g.][]{tabone_rich_2023,arabhavi_abundant_2024}. This approach is often limited by the availability of molecular data in databases such as HITRAN. Because HITRAN is primarily developed for atmospheric applications, isotopologue data for many molecules of astrochemical interest are still incomplete in the MIRI/MRS spectral region, despite the rapid advances in observational sensitivity and resolution enabled by JWST (see \citealt{arabhavi_abundant_2024}). To overcome the complexity in fitting the observed spectra, \citet{arabhavi_brown_dwarf_2025} proposed a purely observational diagnostic for gas column densities, the use of $\rm C_2H_2$-to-\species\ flux ratios. Due to the limited data for \species, this diagnostic could not be tested nor calibrated, leaving it so far as a qualitative indicator. The new data enables a quantitative analysis of this proposed diagnostic.

\begin{figure}[ht!]
   \centering
   \includegraphics[width=\hsize]{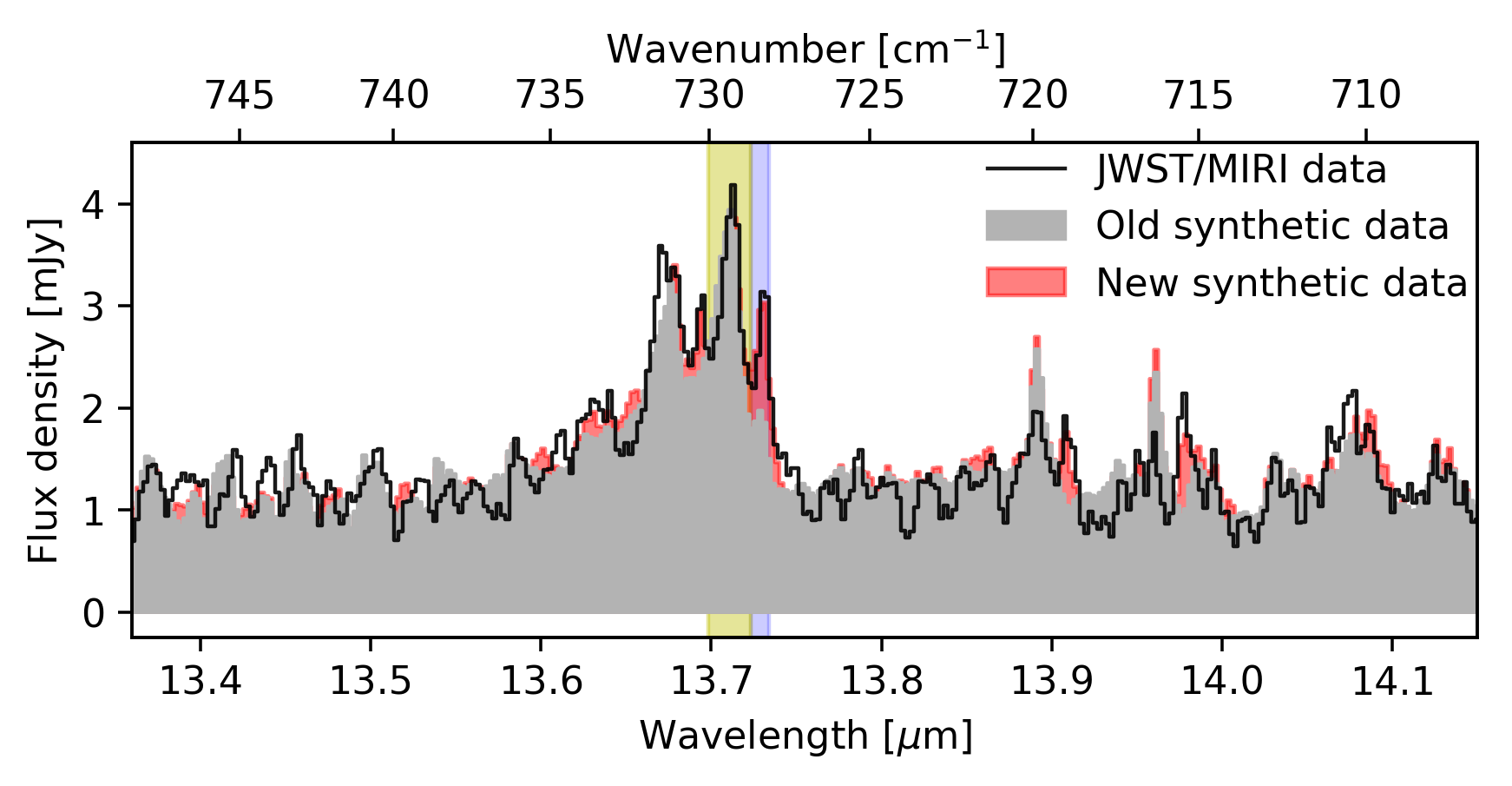}
      \caption{Comparison of the synthetic ($\rm C_2H_2$\,+\,\species) spectra and observed JWST/MIRI spectrum of the protoplanetary disk around ISO-ChaI 147. The black line corresponds to JWST/MIRI observation of the disk after subtracting the continuum and estimated contributions of molecules other than $\rm C_2H_2$ or \species\ as reported by \citet{arabhavi_abundant_2024}. The grey and red shaded regions show the contributions of $\rm C_2H_2$ and \species\ based on HITRAN data and this work, respectively. Prominent \species \, features near 13.73, 13.91, and 13.98 $\mu$m were previously absent and now very well match the astronomical spectrum.} Blue and yellow shaded regions show the wavelength regions used to measure the flux ratio $\rm F_{^{13}CCH_2}$/$\rm F_{C_2H_2}$. 
         \label{fig:fitting_regions}
   \end{figure}

\begin{figure}
    \centering
    \includegraphics[width=0.9\linewidth]{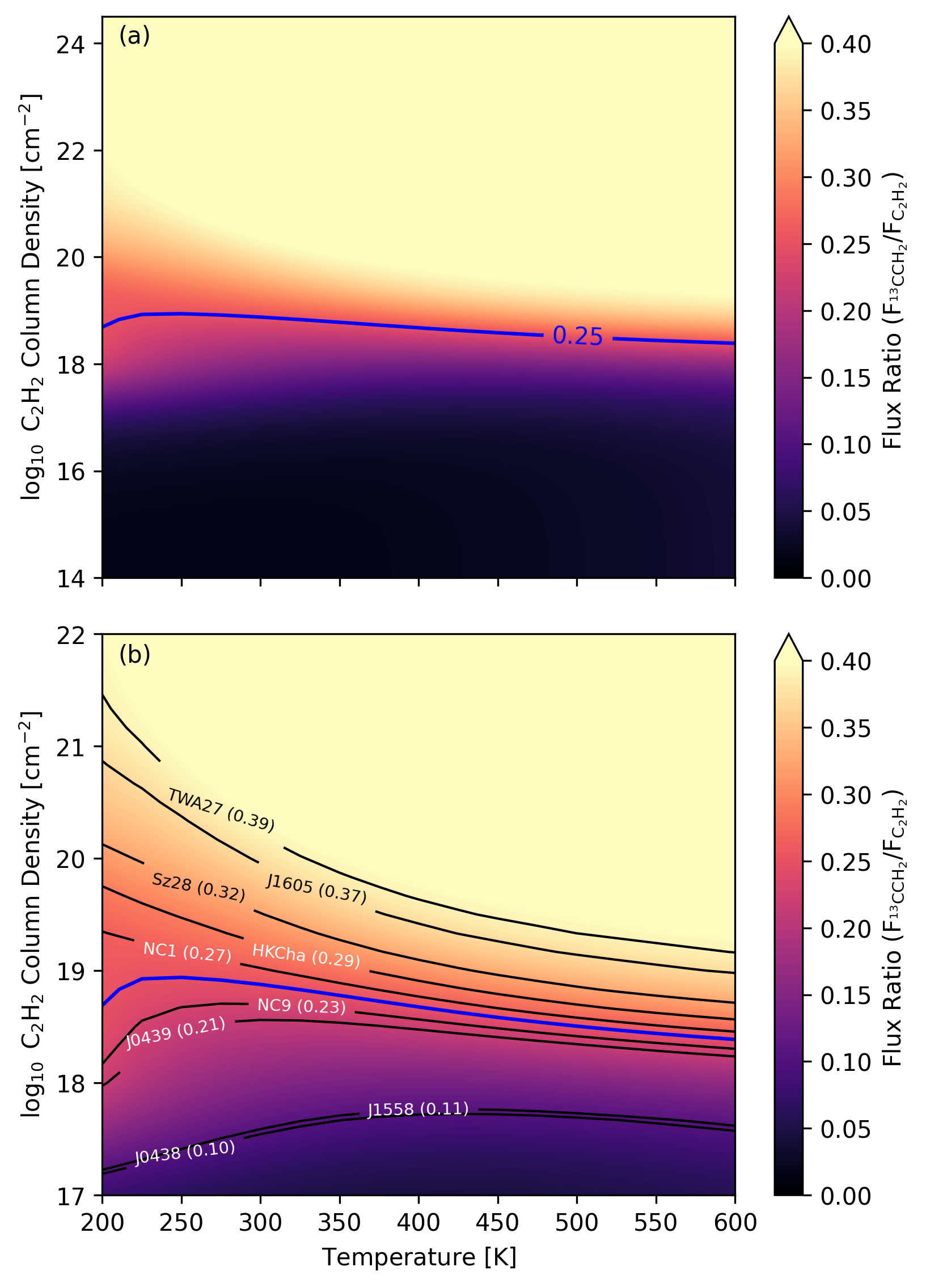}
    \caption{\textit{Top} panel: Flux ratios of primary Q-branch peaks of \species\ and $\rm C_2H_2$ from synthetic slab model spectra using the new spectroscopic data presented in this work. The blue contour corresponds to a flux ratio of 0.25. \textit{Bottom} panel: Zoom-in on the \textit{top} panel, showing the flux ratios measured in VLMS disk spectra as contours on top. The contour corresponding to the VLMS source ISO-ChaI 147 (or IC147) is not shown since the measured flux ratio (0.43) lies outside the explored parameter space.}
    \label{fig:flux_ratio_contour}
\end{figure}

With our new \species\ data we have generated a grid of slab models spanning column densities between $10^{14}$--$10^{24.5}\rm ~cm^{-2}$ and temperatures of 200--600~K. These models include mutual line overlap between $\rm C_2H_2$ and \species. We measured the fluxes of \species\ and $\rm C_2H_2$ in the wavelength ranges 13.723--13.734~\textmu m and 13.698--13.723~\textmu m \cite[following][]{arabhavi_brown_dwarf_2025}, respectively. These regions are shown in Fig.\,\ref{fig:fitting_regions} along with the ISO-ChaI 147 (IC147) spectrum observed with JWST, and synthetic spectra of \species\ and $\rm C_2H_2$ for illustration purposes. The ratio of these fluxes are shown in Fig.\,\ref{fig:flux_ratio_contour}a. The figure points out that this ratio indeed strongly depends on the column density while not being sensitive to temperature at $\rm C_2H_2$ column densities less than approximately $10^{22}\rm ~cm^{-2}$ (as shown by the gradient field).

The flux ratios measured from the observed VLMS spectra from the MINDS sample range between 0.1 to 0.43 \citep{arabhavi_brown_dwarf_2025}. The reported $\rm C_2H_2$ temperatures are typically in the range of 300--500~K \citep[e.g.][]{tabone_rich_2023,arabhavi_abundant_2024,kanwar_minds_2024,morales-calderon_minds_2025}. Figure\,\ref{fig:flux_ratio_contour}b shows that the column densities can be constrained accurately to within an order of magnitude using the flux ratios (assuming previously reported temperature ranges). This provides a powerful and fast conversion of flux ratio to column density.

Notably, pure rotational emission lines of water are detected only in sources with a flux ratio below 0.25 (the blue contour) \citep[confirmed in J0438, J1558, J0439, and tentative in NC9; ][]{2025ApJ...984L..62A}. This directly supports theoretical models demonstrating that at higher column densities, hydrocarbons effectively outshine water \citep{2025ApJ...984L..62A}. Our results reinforce the correlation between the flux ratio and hydrocarbon diversity reported by \citet{arabhavi_brown_dwarf_2025}. As the $\rm C_2H_2$ column density increases, traced by a higher flux ratio, less abundant hydrocarbons accumulate sufficient column densities to be visible in the emission spectra. The extremes of our sample clearly illustrate this trend. Sources with the lowest flux ratios (J1558 and J0438) fall more than a factor of two below the rest of the sample or an order of magnitude lower $\rm C_2H_2$ column density, with $\rm C_2H_2$ as their only firmly detected hydrocarbon. In contrast, the remaining sources reveal a plethora of hydrocarbons, with IC147 and TWA27 exhibiting both the highest flux ratios and the richest hydrocarbon diversity.

One caveat is that we used a single slab model component to calculate these ratios, whereas in reality multiple components indicating a column density gradient contribute to the observed fluxes \citep[e.g.][]{tabone_rich_2023}. The shortcomings of a single component slab model is clearly illustrated with IC147; with its observed flux ratio of 0.43 \citep{arabhavi_brown_dwarf_2025}, it falls completely outside the modelled parameter space. This extreme value points to underlying complexities not captured by a single component, such as exceptionally high column densities, strong vertical or radial gradients, or isotopic fractionation. Any additional components modifying the flux ratio would likely be very high column density models, which form pseudo-continua following a flat blackbody curve beneath the Q-branch. While this would introduce a small offset, the fundamental relationship between flux ratio and column density of the optically thinner component would still remain robust.

\section{Conclusion}
In this paper a more complete set of mid-infrared ro-vibrational transitions for \species\ has been presented, containing several hot bands belonging to the \textnu$_5$ system around 13.7~\textmu m. This is a large improvement compared to the HITRAN spectroscopic database, which currently contains just the fundamental \textnu$_5$ band in the JWST MIRI/MRS spectral range \citep{hitran2024}. This new dataset opens up possibilities for more thorough analysis of VLMS disk spectra, taken with JWST's MIRI instrument. In a synthetic slab model, the relative contribution of these hot-band transitions to the flux has been shown to be crucial in accurately reproducing the spectrum of \species.

A previously proposed method to estimate the column density of $\rm C_2H_2$ based on flux ratios has been confirmed to work. The method is only weakly dependent on temperature for column densities up to approximately $10^{22}\rm ~cm^{-2}$, and yields column density estimates to within an order of magnitude.

Our work shows the importance of including high energy vibrational states and corresponding ro-vibrational transitions into emission models for the analysis of infrared spectra of protoplanetary disks. Future work should focus on adding additional high-resolution ro-vibrational laboratory data that is available on \species\, and those of other species currently lacking spectroscopic data like \element[][13]{C} isotopologues and hot bands of other, larger hydrocarbon species \citep{kamp_minds_2023}.

\section*{Data availability}
The data file in HITRAN 160-par format is openly  available on Zenodo at https://doi.org/10.5281/zenodo.24346068.

\begin{acknowledgements}
      This work has been supported by the Nederlandse Organisatie voor Wetenschappelijk Onderzoek (NWO) Dutch Astrochemistry Network (grant no. ASTRO.JWST.001). A portion of this research was carried out at the Jet Propulsion Laboratory, California Institute of Technology, under a contract with the National Aeronautics and Space Administration (80NM0018D0004).
      In Bologna, the research activity was supported by the Space It Up! project funded by the Italian Space Agency, ASI, and the Ministry of University and Research, MUR, under contract n. 2024-5-E.0 -- CUP n. I53D24000060005; by MUR (PRIN Grant Numbers P2022ZFNBL and 20225228K5). IK acknowledges support by ERC grant 101201150 DISKS-ROCK.
\end{acknowledgements}

\bibliographystyle{aa}
\bibliography{ref}

\end{document}